\documentclass[trackchanges,twocolumn]{aastex701}
\graphicspath{ {./} }

\usepackage{amsmath}
\usepackage{epstopdf}
\usepackage{hyperref}

\begin{document}

\title{A CNN-based Morphological Examination of Two Galaxy Mergers \& their Observability Timescales in the High-Temporal-Resolution TNG50 Subboxes}

\author[orcid=0009-0009-2378-8607,gname='Austin',sname='Fraley']{Austin D. Fraley}
\affiliation{Department of Physics, University of Florida, Gainesville, FL 32611, USA}
\email[show]{fraley.a@ufl.edu}  

\author[orcid=0000-0002-2183-1087,gname='Laura',sname='Blecha']{Laura Blecha} 
\affiliation{Department of Physics, University of Florida, Gainesville, FL 32611, USA}
\email{lblecha@ufl.edu}

\author[orcid=0000-0001-7120-2433,gname=Aimee,sname=Schechter]{Aimee L. Schechter}
\affiliation{Minnesota Institute for Astrophysics, University of Minnesota Twin Cities, Minneapolis, MN 55455, USA}
\email{aimees@umn.edu}

\author[orcid=0000-0001-7120-2433,gname=Xuejian,sname=Shen]{Xuejian Shen}
\affiliation{Center for Astrophysics, Harvard \& Smithsonian, Cambridge, MA 02138, USA}
\email{jacob.shen@cfa.harvard.edu}

\author[orcid=0000-0001-8627-4907,gname=Julie,sname=Comerford]{Julia M. Comerford}
\affiliation{Department of Astrophysical \& Planetary Sciences, University of Colorado, Boulder, CO 80309, USA}
\email{julie.comerford@colorado.edu}


\begin{abstract}

Constraints on the galaxy-galaxy merger rate have taken on new importance for interpreting the recent pulsar timing array evidence for a nanohertz gravitational wave background. Empirical merger rate estimates depend on the timescale over which systems appear as galaxy pairs or remain morphologically disturbed. We use high-time-resolution data from the TNG50 cosmological simulation to study observable merger features at $\sim 50$ Myr intervals over multi-Gyr timescales. As case studies, we identify two gas-rich galaxy mergers within the TNG50 ``subboxes" and employ a realistic mock HST/CANDELS image pipeline. A pre-trained convolutional neural network is applied to identify mergers versus non-mergers. For both systems, the average merger observability timescale is $\sim900$ Myr, but they exhibit significant differences in their observability patterns. The ``minor" merger (a massive, low-redshift merger with mass ratio $q=0.24$) has a nearly continuous observability window that begins $\sim200$ Myr before coalescence. The long post-merger observability time is accompanied by intense star formation quenching. The ``major" merger (less massive and at a higher redshift of $z=0.62$) instead exhibits modest star formation enhancement throughout. It has multiple discontinuous merger windows starting $\sim 1.5$ Gyr before the merger and is observable for $<300$ Myr post-merger. Star formation, AGN feedback, merger dynamics, redshift, mass, and mass ratio all contribute to these distinct observability patterns. Our findings suggest that empirical estimates of merger timescales and merger rates are more sensitive to selection effects than if a continuous observability window centered on the merger time were assumed.


\end{abstract}



\section{Introduction}

Galaxy mergers play an important role in the growth and evolution of large-scale structures across cosmic time, shaping their morphologies and growing their mass. \citet{Toomre_1972} performed the first numerical simulations of merging disc galaxies, demonstrating the transformative impact of tidal interactions. Subsequent studies have shown that major mergers (mass ratio $0.25 \leq q \leq 1$) are the primary driver of highly asymmetric galaxies and tidal features \citep{Conselice_2003,Casteels_2014}. In addition to major mergers, minor mergers (mass ratio $q \leq 0.25$) also contribute to shaping and growing galaxies in complex processes that depend on the galaxy's initial morphology and physical properties \citep[e.g.,][]{Dekel2009,zolotov2015,Welker2017,Martin2018}. Moreover, \citet{Kaviraj2014} estimated that minor mergers account for $\sim 40\%$ of star formation in local spirals.


In addition, mergers can redistribute the gas reservoir within galaxies, leading to enhanced star formation \citep[e.g.,][]{Larson&Tinsley1978,Patton2020,Schechter2025} and  luminous active galactic nuclei (AGN) triggered by supermassive black hole (SMBH) fueling \citep{Sanders1988,Barnes&Hernquist1991}. Feedback from star formation and AGN fueling can in turn heat and expel gas from the system, which reduces the amount of available cold star-forming gas and may quench star formation \citep{HopkinsQuasar2005,Springel2005,ellison_galaxy_2022,petersson_starburst_2023,Heckman2024,ellison_galaxy_2024,casimiro_beyond_2026}. Constraining and understanding the effects of AGN and stellar feedback, among other physical processes, is central to the study of galaxy evolution.

Galaxy mergers lead to the formation of SMBH binaries, which can inspiral and emit gravitational waves detectable by pulsar timing arrays (PTAs). Understanding the merger rate of galaxies across cosmic time is critical for interpreting the evidence for a gravitational wave background (GWB) recently found by PTA collaborations \citep{ParkesPTA2013,NanoGrav2015,IPTA2016,EPTA2016,NanoGRAV2023,EPTA2023,MeerKATPTA2024,InPTA2025,CPTA2025}. Merger observability timescales are a key quantity needed to constrain the galaxy-galaxy merger rate. Moreover, electromagnetic  constraints on galaxy merger rates inform models of SMBH merger rates, which strongly influence the shape and amplitude of the GWB \citep{Simon_2016,SMBHMergerModel2025}. Constraints on SMBH merger rates are also crucial for the upcoming Laser Interferometer Space Antenna (LISA; \citealt{baker2019laserinterferometerspaceantenna}) mission, which will detect SMBH mergers out to $z\sim20$.

Inferred observability timescales depend on the merger stage as well as the method used to identify mergers; therefore, resolving the evolution of morphological features has important consequences for interpreting merger fractions and rates. Previous studies have calculated cosmologically averaged observability timescales of galaxy mergers using various methods, including close pair separations \citep{DePropris&Conselice2007,Kitzbichler&White2008,LotzMajorMinorMergers2011,Jiang2014,O_Leary_2021} and nonparametric morphological statistics \citep{Lotz2008,LotzMajorMinorMergers2011,wilkinson_limitations_2024,yanagawa2025,sampaio_probabilistic_2026}, to constrain the galaxy-galaxy merger rate. Simulations have also been used to calibrate observability timescales for close-pair selection criteria \citep{Snyder2017,Conselice2022}. More recent studies have explored novel approaches to constraining observability timescales—specifically in the post-merger regime, using machine learning \citep{ferreira_galaxy_2024, MummisII2026}. However, galaxies can evolve on much shorter timescales than standard simulation snapshots provide, potentially obscuring the evolution of merger features. Resolving subtle changes in morphology requires substantially higher temporal resolution than is typically available in standard cosmological simulation output.


Cosmological hydrodynamical simulations such as IllustrisTNG \citep{TNG_Nelson_2019}, EAGLE \citep{Eagle2015}, Horizon-AGN \citep{HorizonAGN2017}, and Simba \citep{Simba2019} provide self-consistent environments in which galaxy evolution can be traced across cosmic time; equally important, they incorporate various feedback mechanisms that regulate the growth and drive the evolution of galaxies. IllustrisTNG \citep{Marinacci2018,Naiman2018,Nelson2018,Pillepich2018,Springel2018} is commonly used to create mock images in combination with radiative transfer simulations. The TNG simulation suite reproduces basic galaxy properties and statistics at $z=0$ \citep{TNG_Nelson_2019} alongside a mixture of elliptical and disc galaxy morphologies \citep{Vogelsberger2015,Snyder2015,Torrey2015}, providing a strong foundation for morphological evolution analysis using synthetic observations. However, cosmological simulations have relatively large time intervals between their standard snapshots that limit our ability to resolve the evolution of short-lived and intermittent morphological features. For example, TNG50 varies its temporal resolution across standard snapshots ranging from $\sim100-200$ Myr. We address this limitation using the  subbox snapshots in TNG50, which provide substantially higher temporal resolution for a sub-volume of the simulation within the cosmological environment of the full box.

The classification of galaxy morphologies and identification of mergers has traditionally been performed through visual inspection and nonparametric morphological statistics. \textit{Galaxy Zoo}—a citizen scientist project focused on galaxy morphology—has been broadly successful at classification through visual inspection \citep{GalaxyZooMorph,GalaxyZoo1_2011,GalaxyZoo2_2013,GalaxyZooCANDELS2016,willett_galaxy_2017,GalaxyZooCosmicDawn2026}. Meanwhile, nonparametric systems like Concentration-Asymmetry-Clumpiness (CAS, \citealt{Conselice_2003}) and the $G-M_{20}$ relation \citep{Lotz_2004} provide quantitative measures of the galaxy structure by describing their light distribution \citep{BaesNonparametricMorph2020,Ren_2024,getachewworeta2025agncontributionmorphologicalparameters}. However, both approaches have unique weaknesses; visual inspection costs many human hours and is inherently subjective, while nonparametric morphological statistics are sensitive to merger stage, image resolution, and wavelength. The limitations of historical classification methods motivate alternative frameworks for identifying mergers that are designed to mitigate some of these drawbacks.

Convolutional neural networks (CNNs) are a type of deep learning tool primarily used for image recognition tasks; they work by passing consecutive convolutional filters over an image that identify increasingly complex structures and patterns. Several works have successfully used CNNs to classify galaxy morphologies, showing that they outperform nonparametric methods and, in some aspects, visual inspection \citep{ackerman2018,Bickley2021,Schechter_2026}. Moreover, \citet{MUMMIS2024} developed a Multi Model Merger Identifier (MUMMI) that uses a CNN and vision transformer with jury-based decision making, achieving $95\%$ pure classifications up to Gyr-long timescales. Since merger histories in cosmological simulations are known by construction, they negate the challenge of obtaining ground truth labels from real observations. Combining cosmological simulations and CNNs enables fast and relatively unambiguous morphological classification that can be used to infer observability timescales. 


However, the realism of mock observations and whether the simulation prescription accurately represents real galaxies determine the effectiveness of the CNN. Regardless of the source of the training set, since CNNs learn only based on the provided training data, biases may arise from the distribution of galaxy masses, mass ratios, merger stages, and redshifts.
The implementation of machine learning (ML) tools demands a degree of transparency, explainability, and understandability. In the context of galaxy evolution, identifying the features that are most influential over the results of morphological classification is invaluable. The field that deals with this topic is eXplainable AI \citep[XAI; e.g.,][]{XAI2019}, and XAI tools are useful for interpreting the output of CNNs that have complex internal architecture. Here we use Gradient-weighted Class Activation Mapping (Grad-CAM), which produces a coarse localization map of the most influential regions related to the target class (i.e., ``nonmerger" or ``merger") \citep{CNN_conference2014,Simonyan2014,Selvaraju_2019}.

In this paper, we create mock images based on the Cosmic Assembly Near-infrared Deep Extragalactic Legacy Survey (CANDELS), the largest Hubble Space Telescope (HST) survey, using subbox snapshot data from TNG50 and radiative transfer simulations to create a realistic mock image pipeline. We analyze these mock images using a binary CNN classifier adopted from \citet{Schechter_2026} that predicts either ``nonmerger'' or ``merger'' to make inferences about the timescale on which merger features remain detectable. The mergers are captured on a 3-3.5 Gyr interval at a time resolution of $\Delta t=50$ Myr. We perform detailed case studies of observability timescales in two mergers, comparing observability patterns to merger stage and the physical properties of each galaxy.


Details on the merger selection from TNG, the subbox data, the radiative transfer simulations, and the mock image pipeline are discussed in Section~\ref{sec:data}. The CNN architecture and workflow are discussed in Section~\ref{sec:CNN}, and the CNN-based classification results are presented in Section~\ref{sec:results} alongside a few prescriptions for determining the observability timescale. In Section~\ref{sec:discussion}, we discuss the relationship between merger observability and merger redshift, mass, mass ratio, gas fraction, and star formation rate (SFR). We employ the Planck cosmological parameters \citep{Planck2015Results} used by IllustrisTNG where $\Omega_{m}=\Omega_{dm}+\Omega_{b}=0.3089$ with baryonic matter density $\Omega_{b}=0.0486$, cosmological constant $\Omega_{\Lambda}=0.6911$, Hubble constant $H_{0}=100\:h\:\textnormal{km}\:\textnormal{s}^{-1}\:\textnormal{Mpc}^{-1}$ with $h=0.6774$, normalization $\sigma_{8}=0.8159$, and spectral index $n_{s}=0.9667$.

\section{Data} \label{sec:data}

The following subsections summarize relevant aspects of the IllustrisTNG cosmological simulations used in this work, describe the selection of the two high-time-resolution galaxy mergers from IllustrisTNG subboxes that serve as case studies in this work, and detail our radiative transfer simulation and mock image creation pipeline. The physical properties of the two mergers are listed in Table~\ref{tab:mergerProps}. Galaxy mergers in the subboxes are sparse (see Section~\ref{sec:ssl}), and these systems are two of the best candidates to investigate merger evolution due to their relatively well-resolved morphologies. The two mergers are also interesting to compare, as they both have a relatively high gas fraction but differ in overall mass and mass ratio, with subhalo 2 undergoing a minor merger and subhalo 12 undergoing a major merger. We generate synthetic observations with TNG particle data using radiative transfer simulations(see Sections \ref{sec:TNG} \& \ref{sec:SKIRT}), then process the images through our CANDELS mock image pipeline (see Section \ref{sec:mocks_pipeline}) adapted from \citet{Schechter_2026} for CNN-based observability timescale calculations.

Typically, TNG100 and TNG300 are used to produce mock images due to their larger volumes—$L_{\textnormal{box}}=100$ Mpc and $L_{\textnormal{box}}=300$ Mpc, respectively—providing a larger sample size \citep{Bickley2021,Bottrell2022,Ferreira_2022,Avrett-Mackenzie2024,Margalef-Bentabol2024,MUMMIS2024}. In contrast, TNG50 is the smallest simulation box with $L_{\textnormal{box}}=50$ Mpc, but it provides the highest spatial and mass resolution, sacrificing sample size for the ability to resolve more detailed structures \citep{Omori2023,Schechter_2026}. The lack of statistical power is further compounded by the smaller subbox volumes, so it is important to note that the results should be interpreted as two detailed case studies and not a representation of cosmologically averaged observability timescales.

\begin{deluxetable*}{lllllllll}
\tablewidth{0pt}
\tablecaption{Merger Properties: The stellar, gas, and DM masses are reported as the maximum past mass of the remnant galaxy. Note that the BH masses are also reported as the remnant mass after they have merged. The mass ratio $q$ is based on the maximum past stellar mass of each progenitor while the gas fraction is based on the maximum past stellar and gas mass of each progenitor.}

\tablehead{
\colhead{Subfind ID} & \colhead{$M_{\star}$ $[M_{\odot}]$} & \colhead{$M_{\textnormal{gas}}$ $[M_{\odot}]$} & \colhead{$M_{\textnormal{DM}}$ $[M_{\odot}]$} & \colhead{$M_{\textnormal{BH}}$ $[M_{\odot}]$} & \colhead{$q$} & \colhead{$f_{\textnormal{gas}}$} & \colhead{$z$}
}

\startdata
2 (Minor) & $1.96\times10^{11}$ & $2.04\times10^{11}$ & $3.09\times10^{12}$ & $4.38\times10^{8}$ & $0.24$ & $0.51$ & $0.15$ \\
12 (Major) & $3.35\times10^{10}$ & $7.09\times10^{10}$ & $4.89\times10^{11}$ & $2.36\times10^{7}$ & $0.92$ & $0.68$ & $0.62$
\enddata
\end{deluxetable*}\label{tab:mergerProps}

\subsection{IllustrisTNG} \label{sec:TNG}

IllustrisTNG is a cosmological simulation that uses the moving-mesh N-body$+$magneto-hydrodynamical \texttt{AREPO} \citep{AREPO2010,AREPO2016} code \citep{PillepichJan2018,PillepichMar2018,Pillepich2019,AREPO2019,TNG_Nelson_2019,Weinberger_2020}. In particular, \texttt{AREPO} uses an unstructured, moving Voronoi mesh that adapts to the local fluid velocity to solve the equations of hydrodynamics. Three primary simulation volumes are available: TNG50, TNG100, and TNG300, with box side lengths of 51.7 Mpc, 110.7 Mpc, and 302.6 Mpc, respectively. We use TNG50 in this work because it has the highest spatial and mass resolutions, which favor a detailed morphological analysis. Specifically, we use the highest-resolution TNG50-1 volume, which has a dark-matter particle mass of $4.5\times 10^5 M_{\odot}$, a baryonic mass resolution of $8.5\times10^4 M_{\odot}$, and a minimum gas gravitational softening length of $0.05 h^{-1} ckpc$.

The IllustrisTNG simulations include a suite of sub-grid models galaxy formation processes including star formation and stellar feedback, gas cooling and metal enrichment, black hole formation, accretion, feedback, and mergers.  
Black hole growth is modeled using the Eddington-limited, Bondi-Hoyle-Lyttleton accretion rate \citep{HoyleLyttleton1939,Bondi&Hoyle1944,Bondi1952,Weinberger2016}.
Full descriptions of the IllustrisTNG sub-grid models can be found in \citet{PillepichJan2018,PillepichMar2018}.



TNG uses the \texttt{sublink} algorithm to construct merger trees at the subhalo (galaxy) level \citep{Sublink2015}. A merger occurs when the progenitors of a given subhalo share the same descendant ID, merging in snapshot $S$ and producing a descendant in snapshot $S+1$. 

\subsubsection{TNG50-1 Subboxes \& the Subbox Subhalo List} \label{sec:ssl}

\begin{figure}
\includegraphics[width=0.5\textwidth]{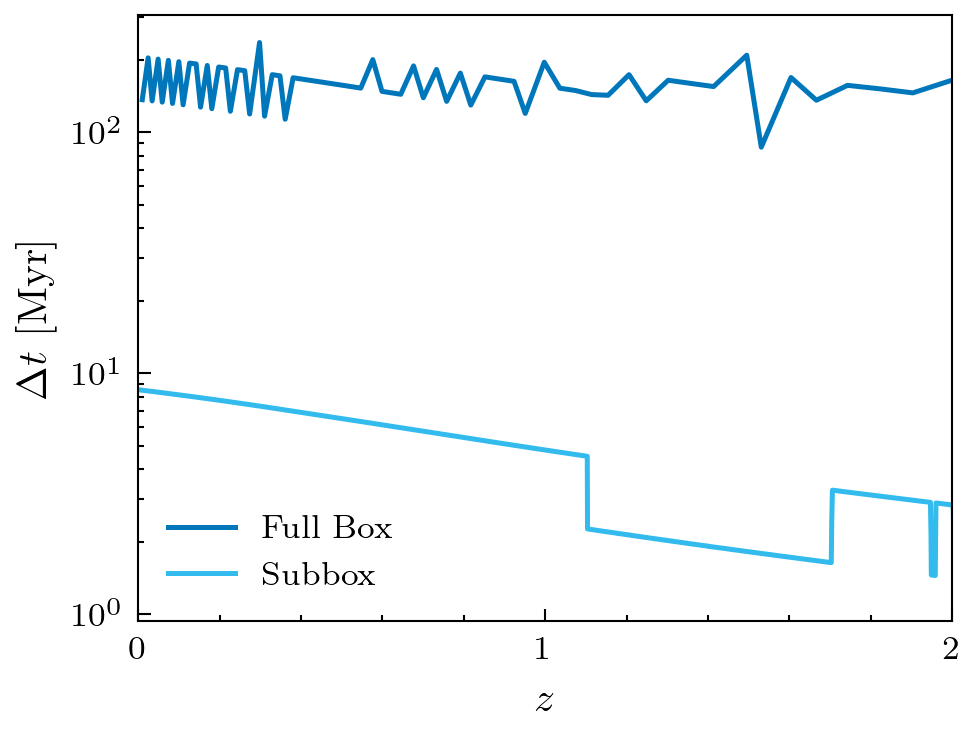}
\caption{Comparison of the TNG50-1 full box and subbox snapshot time resolutions. The time difference $\Delta t$ between neighboring snapshots is shown in log-scale as a function of redshift. An order of magnitude difference between subbox and full box time resolution supports a more detailed morphological analysis.}
\label{fig:timeRes}
\end{figure}

\begin{figure*}
\includegraphics[width=1.0\textwidth]{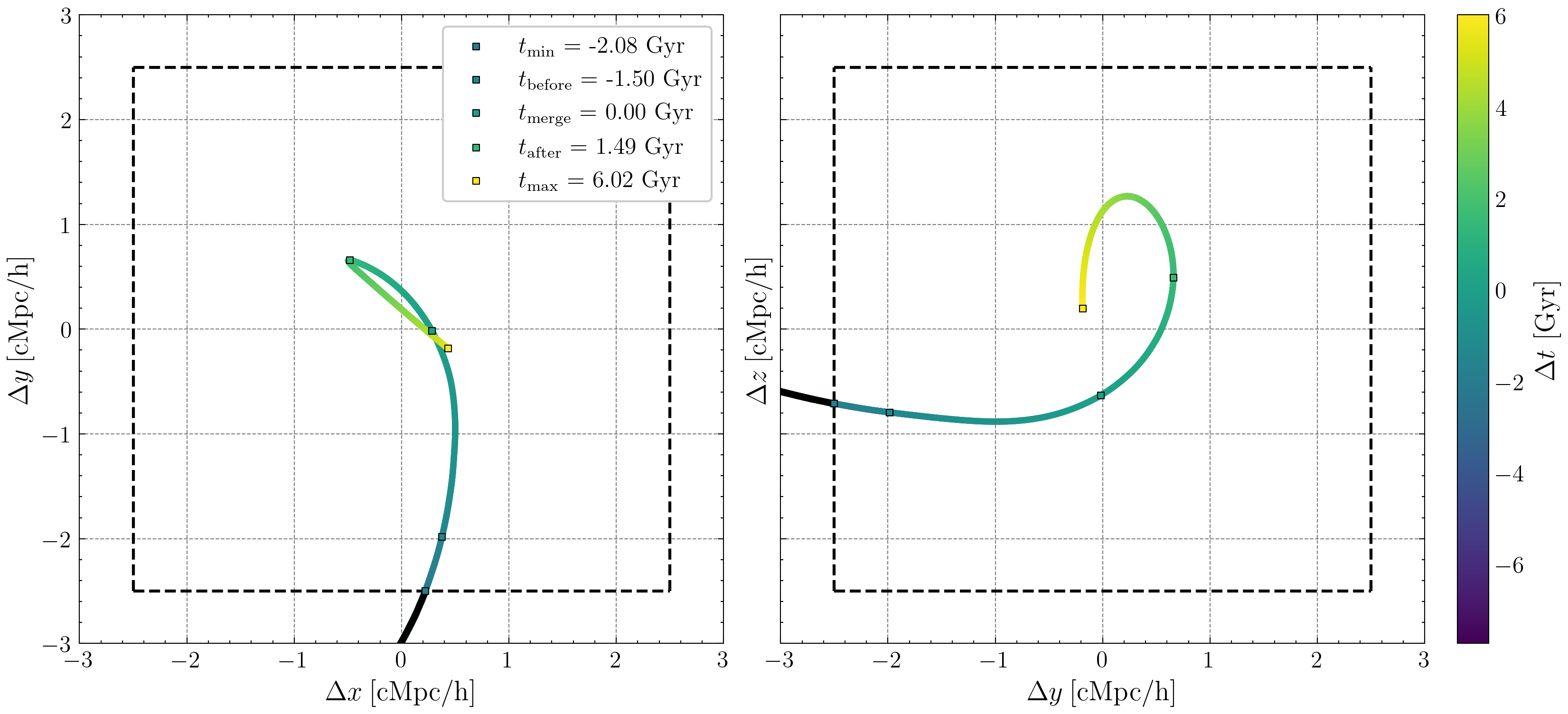}
\caption{The trajectory of the major merger across cosmic time. Several times of interest are marked with squares including a 3 Gyr window centered on the merging snapshot. The subhalo's minimum and maximum subbox snapshots are marked, which indicates the minimum and maximum subbox snapshots that the subhalo can be found inside of the subbox. It is important to note that these two fields can be misleading if a subhalo briefly enters the subbox, exits, then reenters at a later time.}
\label{fig:subhalo_traj}
\end{figure*}

TNG50 includes three ``subboxes," labeled \texttt{0}, \texttt{1}, \& \texttt{2}, which are subregions of the full volume for which snapshots are output at much higher time resolution than the full-volume snapshots. These subbox data are typically used to create animations of cosmic evolution for visualization purposes. The subboxes have fixed comoving size and coordinates, and particle positions are expressed relative to the full box, such that it is straightforward to translate coordinates to the reference frame of a subbox or subhalo of interest. Unlike the full box, subboxes do not have periodic boundaries---particles outside of the subbox are physically outside and do not wrap around to the opposite face. The known merger histories of galaxies in TNG, coupled with the high time resolution available in the subbox regions, make these data a great virtual laboratory for exploring merger observability timescales, enabling the training, validation, and testing of deep learning models. 

Figure~\ref{fig:timeRes} compares the temporal resolution of TNG50-1's full box and subbox snapshots. The subbox output provides substantially higher temporal resolution than the full box, including nonuniform time intervals that reach $\Delta t \sim 8.5$ Myr near $z=0$. Each subbox has 3600 snapshots that span the interval covered by 100 full box snapshots with redshift $z \in \lbrack 127,0 \rbrack$, significantly increasing the detail at which the morphological evolution of mergers may be studied. Because the subboxes comprise a tiny fraction of the full volume (subbox $\texttt{2}$ is only $0.3\%$ of the full box volume), only a limited number of mergers are well-contained within the subbox over $\gtrsim$ Gyr timescales; these are insufficient to build a statistical sample of merging galaxies. Instead, we identify two galaxy mergers to analyze in detail as case studies. In this work, we focus on subbox \texttt{2} because it contains the most massive cluster at $z=0$ of $2\times10^{14}$ M$_{\odot}$. Within this overdense region, we select two relatively low-redshift galaxy mergers that lie within the subbox volume throughout the 3-3.5 Gyr timespan of interest around the merger. One is a nearly equal-mass merger at $z=0.62$ with a combined stellar mass of $M_* \sim 6.1\times 10^{10} M_{\odot}$; we refer to this as the ``major" merger. The other merger is more massive (combined $M_*\sim2.4\times10^{11}$), occurs at a lower redshift of $z=0.15$, and has a mass ratio of $q=0.24,$ falling just below our definition of a major merger ($q\geq 0.25$). We therefore refer to this as the ``minor" merger, though one should bear in mind that it barely qualifies for this designation. More detailed properties of these merging galaxies are given in Table~\ref{tab:mergerProps}.


In addition to the subbox snapshots, the Subbox Subhalo List (SSL) is a catalog that describes the intersection between the subhalo merger trees and the subboxes \citep{SSL_Nelson_2019}. This catalog is useful for tracking mergers present in the subbox and enabling morphological analysis at high time resolution. Figure~\ref{fig:subhalo_traj} shows the position of the major merger as a function of time, illustrating that it is well-contained within the subbox on a $> 3$ Gyr interval. We traverse the merger trees of subhalo IDs from the SSL and identify mergers based on these minimum particle and mass ratio requirements: $N_{\textnormal{DM}} \geq 10$, $N_{\textnormal{gas}} \geq 10$, $N_{\textnormal{star}} \geq 10$, $N_{\textnormal{BH}} \geq 1$, and $q \geq 0.1$. Note that the mass ratio $q$ is defined as the ratio of the progenitors' stellar masses such that $q \leq 1$.

Because the subbox snapshots lack complementary group catalogs specifying the particles and cells belonging to a given subhalo, we identify the constituent stellar particles and gas cells for radiative transfer simulations as follows. We simply include every particle within the aperture's field of view relative to the subhalo's position given by the SSL. Additionally, we use the TNG web API to produce small files containing particle information on the progenitors from the full box. The API is a useful supplementary tool because each full box snapshot has a subbox snapshot counterpart, which means we can easily track BH particles bound to each progenitor using their subfind IDs; this ensures we only include BHs bound to the progenitors.

\subsection{Stellar Kinematics Including Radiative Transfer (SKIRT) Simulations} \label{sec:SKIRT}

\texttt{SKIRT} is a Monte Carlo radiative transfer code that models the physical processes that determine how light propagates through a medium \citep{Baes_2003,baes2024tng50skirtatlaspostprocessingmethodology,baes2024tng50skirtatlaswavelengthdependence,camps2020skirt9redesigningadvanced}. The simulation emulates scattering, absorption, and emission by the transfer medium, which is composed of gas and dust. Several simulation modes are available, with the extinction-only mode being the primary avenue for our analysis (no re-emission). Each snapshot is modeled in the rest-frame with the camera placed 10 Mpc away from the galaxy. Moreover, we select the field of view to scale with redshift as FOV$=100/(1+z)$ kpc. The selected HST filters justify our exclusion of re-emission through gas and dust; F160W, F814W, and F606W do not observe in the far-IR. We launch 10 billion photon packets with rest wavelengths $0.125\:\mu \textnormal{m} < \lambda_{0} < 2.5\:\mu \textnormal{m}$ from two primary sources, stellar and black hole particles. 

\subsubsection{SKIRT: The Luminous Sources} \label{sec:skirt_sources}


Stellar particles are separated into two age bins: 1) old particles are those with $t_{\textnormal{age}} > 10$ Myr and 2) young particles are those with $t_{\textnormal{age}} < 10$ Myr. The age of a stellar population can be calculated by taking the difference between its stellar formation time and the current age of the universe at a given subbox snapshot. We use the Flexible Stellar Population Synthesis (FSPS, \citealt{ConroyGunnWhite_2009,ConroyGunn_2010}) model to characterize the SED of old stellar particles, while we use MAPPINGS III \citep{Groves_2008} for young stellar particles, where both models require their own set of input parameters. Lastly, AGN are modeled with an isotropic emission profile of a typical quasar, parameterized by the particle position and bolometric luminosity $L_{\textnormal{bol}}=\epsilon_{r} \dot{M}_{\textnormal{BH}}c^{2}$. Here, $\epsilon_{r}$ is the radiative accretion efficiency, for which we use the classic value of $\epsilon_{r}=0.1$, rather than TNG's value of $\epsilon_{r}=0.2$ used to calculate AGN feedback, $\dot{M}_{\textnormal{BH}}$ is the BH accretion rate, and $c$ is the speed of light in a vacuum.

FSPS assumes an initial mass function (we chose a Chabrier IMF; \citealt{Chabrier2003}) and scales with stellar age and metallicity; in turn, it is useful for modeling a wide array of stellar isochrones, or stellar populations of the same age at different evolutionary stages. In contrast, MAPPINGS III characterizes a stellar population using its SFR, metallicity, compactness, ISM pressure, and photodissociation region (PDR, \citealt{tr_ka_2022,baes2024tng50skirtatlaspostprocessingmethodology}) covering factor. The values for compactness, ISM pressure, and PDR covering factor are $\textnormal{log}(C)=5$, $P=1.38\times 10^{-12}$ Pa, and $f_{\textnormal{\scriptsize PDR}}=0.2$, which are assumed to be constant outside of the far-IR regime—where the SED's shape is significantly influenced by these parameters. MAPPINGS III is useful for characterizing young stellar populations, as they are still partially embedded in their birth cloud.

\begin{figure*}
\gridline{\fig{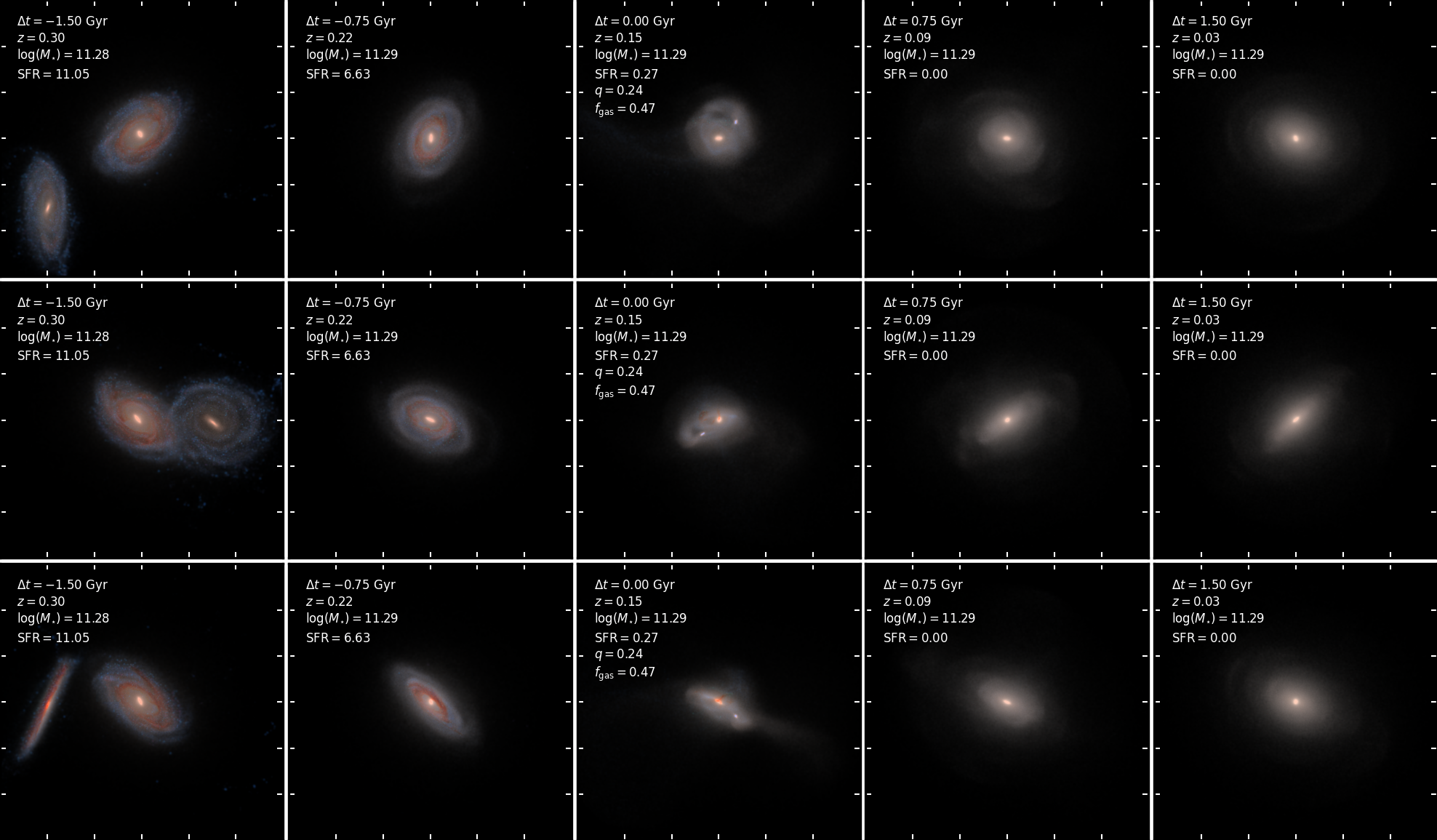}{1.0\textwidth}{}}
\vspace{-20pt} 
\gridline{\fig{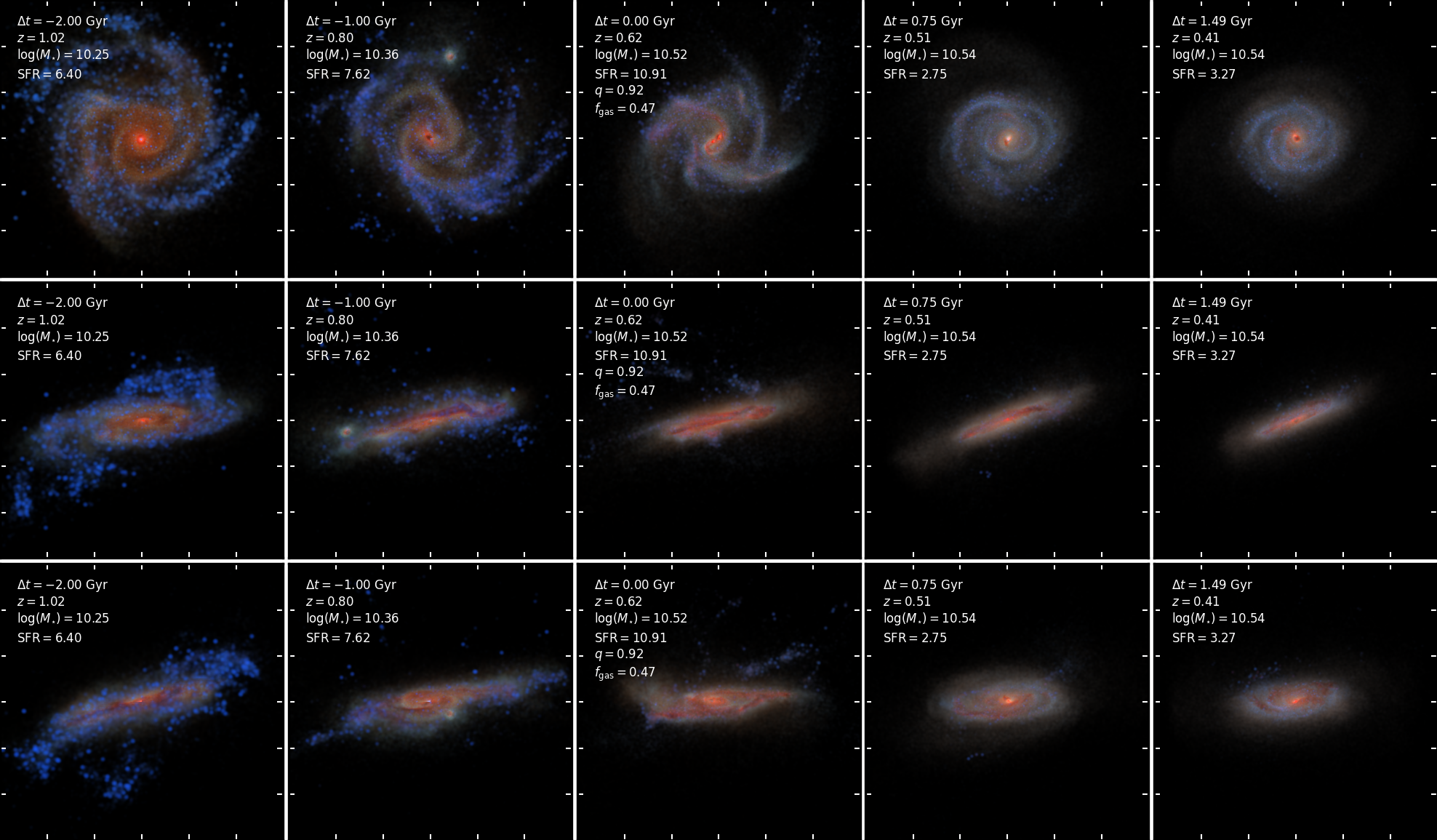}{1.0\textwidth}{}}
\vspace{-15pt} 
\caption{False color images depicting the evolutionary histories of the minor (upper panels) and major (lower panels) mergers created using SKIRT output that has been redshifted and processed through HST filters (F160W, F814W, F606W) representing RGB, respectively. In each set of 15 images, the three rows show three different viewing angles, and the columns show the time evolution of the merger. Several properties are labeled for each snapshot including the time relative to merging $\Delta t$, redshift $z$, stellar mass $\textnormal{log}(M_{\star} )$, and SFR. The merger snapshot itself is labeled with the progenitor mass ratio $q$ and the gas fraction at the time of merging $f_{\textnormal{gas}}$. Conventionally, subhalo 2 undergoes a minor merger ($q=0.24$) while subhalo 12 undergoes a major merger ($q=0.92$), and both systems are relatively gas-rich.}
\label{fig:RGBMerger}
\end{figure*}


\subsubsection{SKIRT: The Dusty Medium} \label{sec:skirt_medium}


A popular method for avoiding reconstruction of the Voronoi tessellation involves resampling the data to an octree because it is computationally faster and avoids possible failures caused by numerical caveats, such as control points residing too close to one another. We imported the relevant gas data—positions, mass densities, integrated masses, and metallicities—into SKIRT and selected the octree refinement method for resampling. 

Furthermore, we chose a minimum refinement level of $k_{\textnormal{min}}=4$ and a maximum refinement level determined by the inequality 

\begin{align}
    L_{\textnormal{domain}}/2^{k} \leq \epsilon^{\textnormal{gas}}_{\textnormal{min,\:phy}},
    \label{eq:kmax}
\end{align}

\noindent where $L_{\textnormal{domain}}$ is the side length of the octree's parent cell, $k$ is a free parameter used to determine the maximum refinement level $k_{\textnormal{max}}$, and $\epsilon^{\textnormal{gas}}_{\textnormal{min,\:phy}}$ is the minimum physical gravitational softening length derived from the minimum comoving gravitational softening length of TNG50-1 $\epsilon^{\textnormal{gas}}_{\textnormal{min,\:com}}=0.074\;\textnormal{ckpc}$. We select the initial cubic cell to have $L_{\textnormal{domain}}=100\;\textnormal{kpc}$, so it matches the field of view at $z=0$. Satisfying the inequality results in a value of $k_{\textnormal{max}}\in[11, 12]$ depending on redshift and ensures that the octree's minimum cell size does not exceed the resolution of the simulation \citep{Vogelsberger_2019,Shen2020}. The cell division criteria is a simple mass fraction threshold set to $2\times10^{-6}$ and is only superseded by the maximum refinement level, $k_{\textnormal{max}}$ \citep{Saftly2014}.

Each gas cell is treated appropriately according to its temperature and star formation rate. Gas cells with $T_{\textnormal{eff}}<8000\;\textnormal{K}$ or $\textnormal{SFR} > 0$ are considered to be part of the cold interstellar medium (ISM), and thus contribute to the dust fraction that is assumed to be locked within the distribution of cold star-forming gas. In contrast, cells that do not meet this criterion (i.e., the hot circumgalactic medium) have their metallicity artificially reduced ($Z\sim10^{-13}$) so that they do not contribute to the dust mass fraction. In effect, this is equivalent to the dust density

\begin{align}
    \rho_{\textnormal{dust}} = \begin{cases}
    f_{\textnormal{dust}}(z)\rho_{\textnormal{g}}Z_{\textnormal{g}}, & T < 8000\;\textnormal{K} \;\textnormal{or}\;\textnormal{SFR} \geq 0 \\
    0, & \textnormal{otherwise}
    \end{cases}.
    \label{eq:density}
\end{align}

\noindent The fraction of dust traced by the gas distribution, $f_{\textnormal{dust}}(z)$, was calibrated in the rest-frame UV by \citet{Vogelsberger_2019} where $f_{\textnormal{dust}}(z)=0.9\times(z/2)^{-1.92}$ is the best fit for $z\in[2, 8]$. For $z<2$, we assume the commonly used Milky Way dust mass fraction of $f_{\textnormal{dust}}=0.4$ \citep{Dwek1998}, as none of the redshifts explored in this work exceed $z\sim1$. For the dust, we use a \citet{Draine&LiDust2007} dust mixture that consists of silicates, graphitic grains, and polycyclic aromatic hydrocarbons (PAHs).

\subsection{CANDELS \& the Mock Image Pipeline} \label{sec:mocks_pipeline}


CANDELS is the largest HST survey designed to document the early stages of galaxy evolution from redshift $z \sim 8$ to $z \sim 1.5$, providing high-resolution images of more than 250,000 galaxies \citep{CANDELS,Koekemoer_2011}. In addition to its deep observations of high-redshift galaxies, CANDELS provides visually classified stellar morphologies for $\sim 50,000$ galaxies at lower redshifts ($0 < z < 4$) \citep{CANDELS2015,CANDELSDeepLearning2015}. The broad wavelength and redshift coverage of CANDELS makes it a suitable reference for resolving mock images of galaxy mergers in the observed optical and near-IR bands. We generate our synthetic observations based on the F160W, F814W, and F606W HST filters, with central wavelengths of 1600 nm, 814 nm, and 606 nm, respectively.


When constructing realistic mock images, it is important to include instrument effects, sky noise, and background objects, ensuring that the CNN learns from data more closely resembling real observations \citep{bottrell_deep_2019}. The full mock image pipeline was adapted from \citet{Schechter_2026} and consists of (1) redshifting, (2) filtering to observed wavelength bands, (3) rebinning to camera pixel scale, (4) convolution with PSF, and (5) adding CANDELS background cutouts. Since all SKIRT simulations are run in the rest frame at a distance of 10 Mpc, we redshift each image, which reduces the brightness by a factor of $(1+z)^{-3}$ in units of spectral flux density. Next, we use \texttt{sedpy} to process the images through the F160W, F814W, and F606W HST filter curves. The filtered images are then resized to the appropriate ACS or WFC3 pixel scales of $0.03''$ or $0.06''$, respectively. Once the image sizes match HST specs, we use \texttt{TinyTim} to obtain a PSF for the instruments and convolve our images. Lastly, random backgrounds with no central galaxy from CANDELS are selected for each filter and added to their respective images. Figure~\ref{fig:RGBMerger} shows false-color images of SKIRT output processed up to the filtering step in the mock image pipeline. Several merger properties are displayed at each subbox snapshot (column) and viewing angle (row).

It is important to note four final processing steps before the images are passed to the CNN: (1) The images are resized from HST camera dimensions to $224\times224$ pixels using \texttt{skimage} to maintain their respective HST pixel scales while satisfying compatibility requirements for our ConvNeXt-nano CNN; (2) The images are normalized to have pixel values between 0 and 1 using the inverse hyperbolic sine stretch from \texttt{Astropy}, enhancing fainter tidal features; (3) The images are clipped to the 0.5th and 99.5th percentiles to reduce the influence of the dimmest and brightest pixels; and (4) The minimum pixel value is subtracted, and the images are divided by their dynamic range to remap the pixel values on the interval $[0, 1]$. Please refer to \citet{Schechter_2026} for a more detailed explanation of the mock image pipeline.

\begin{figure*}
\centering
\vspace{-10pt}
\gridline{\fig{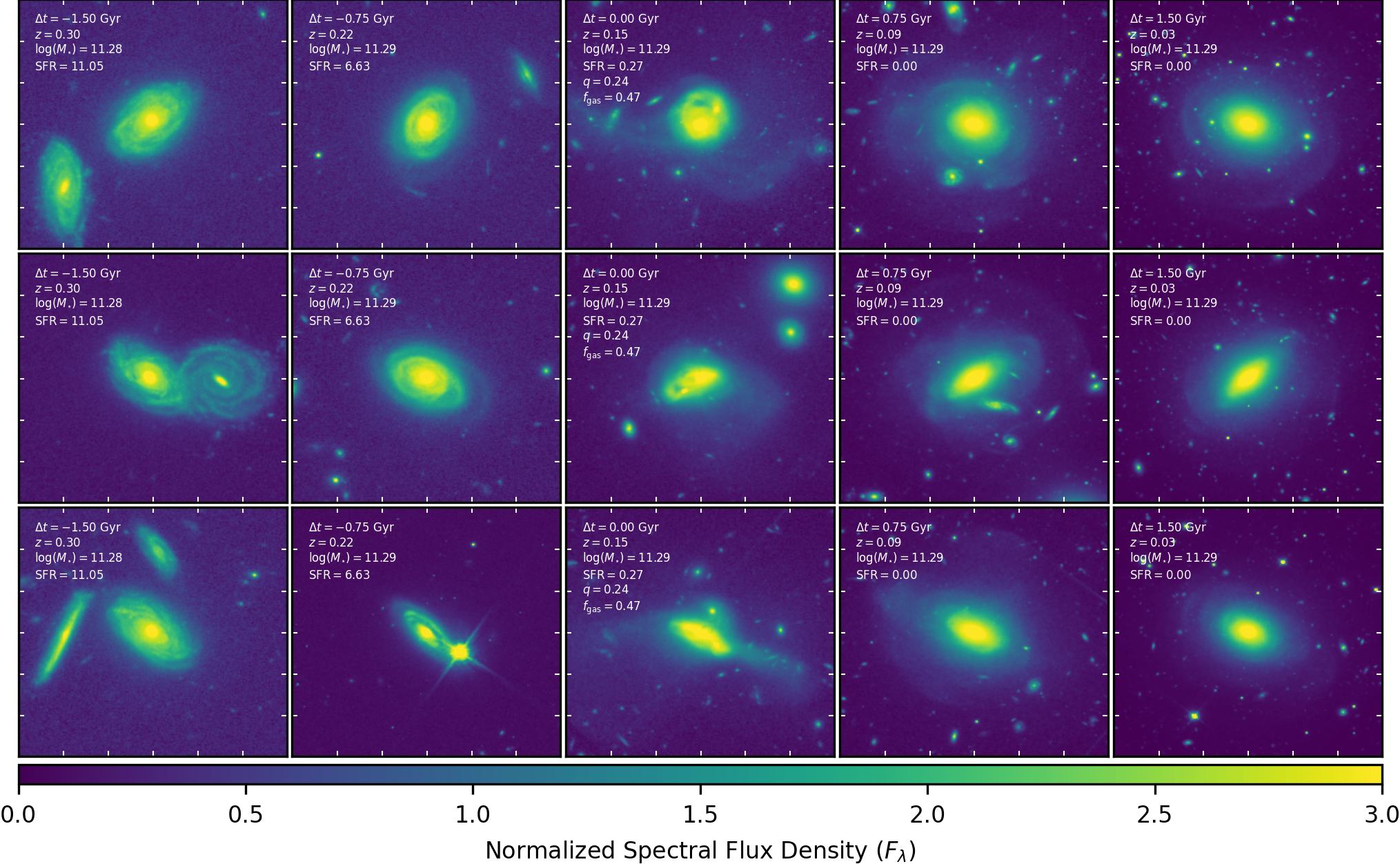}{1.0\textwidth}{}}
\vspace{-20pt} 
\gridline{\fig{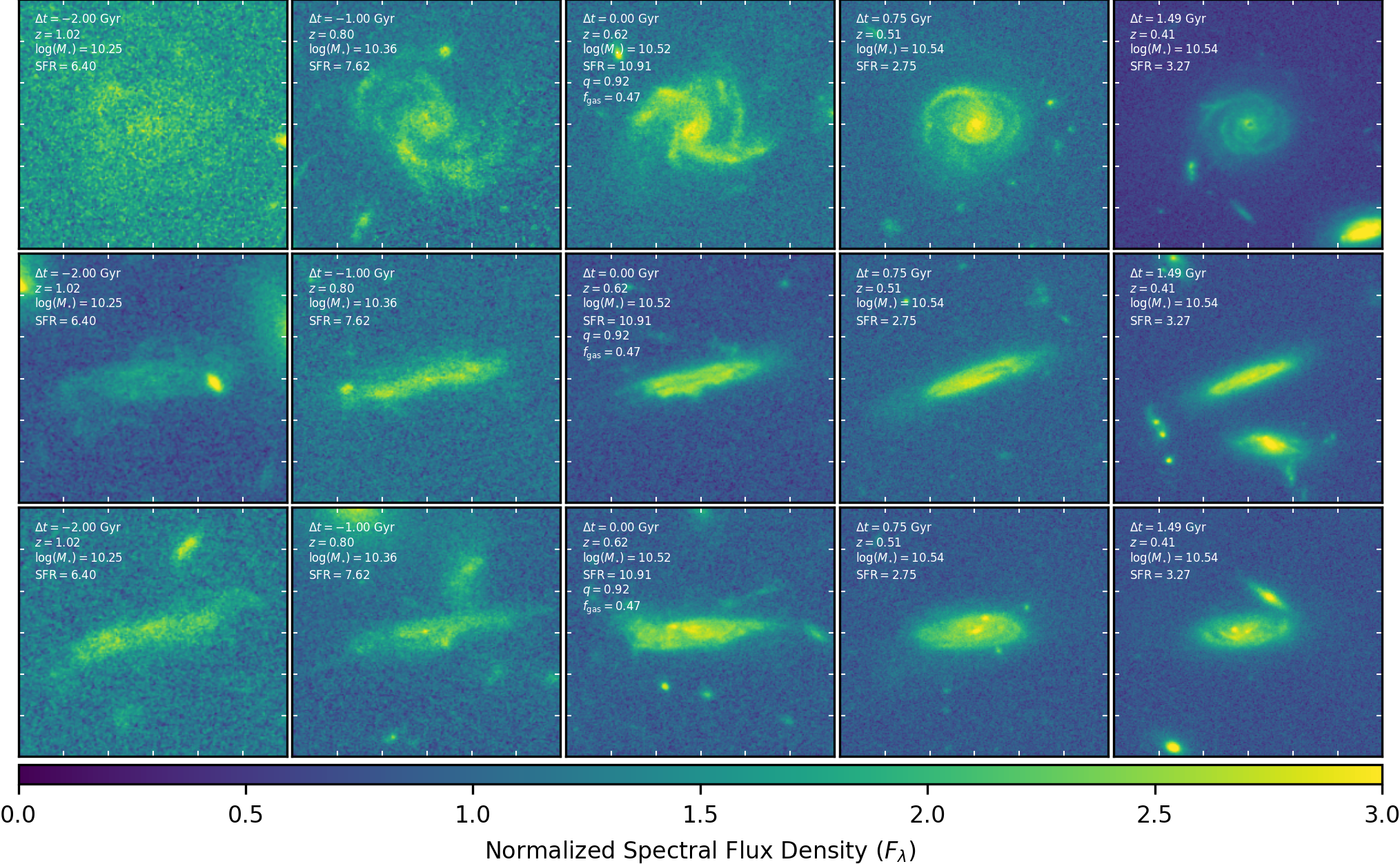}{1.0\textwidth}{}}
\vspace{-20pt} 
\caption{Normalized three-channel mock images (see Section~\ref{sec:mocks_pipeline}) showing the merger histories of the minor (upper panel) and major (lower panel) mergers. The color scale represents the sum of all three bands (F160W, F814W, F606W). Similar to Figure~\ref{fig:RGBMerger}, the rows and columns represent unique snapshots and viewing angles, respectively. Each combination of snapshot and viewing angle is paired with a randomly selected cutout from CANDELS, as would be the case if each merger snapshot were an independent merger identified in a sample of merging galaxies. The minor merger appears to be a classic disc merger while the major merger is more disorganized. The major merger also appears fainter against the background than the minor merger owing to its lower mass and higher redshift.}
\label{fig:CNNRGBRandomBG}
\end{figure*}

\section{Methods} \label{sec:CNN}

\begin{figure*}
\centering
\includegraphics[width=1.0\textwidth]{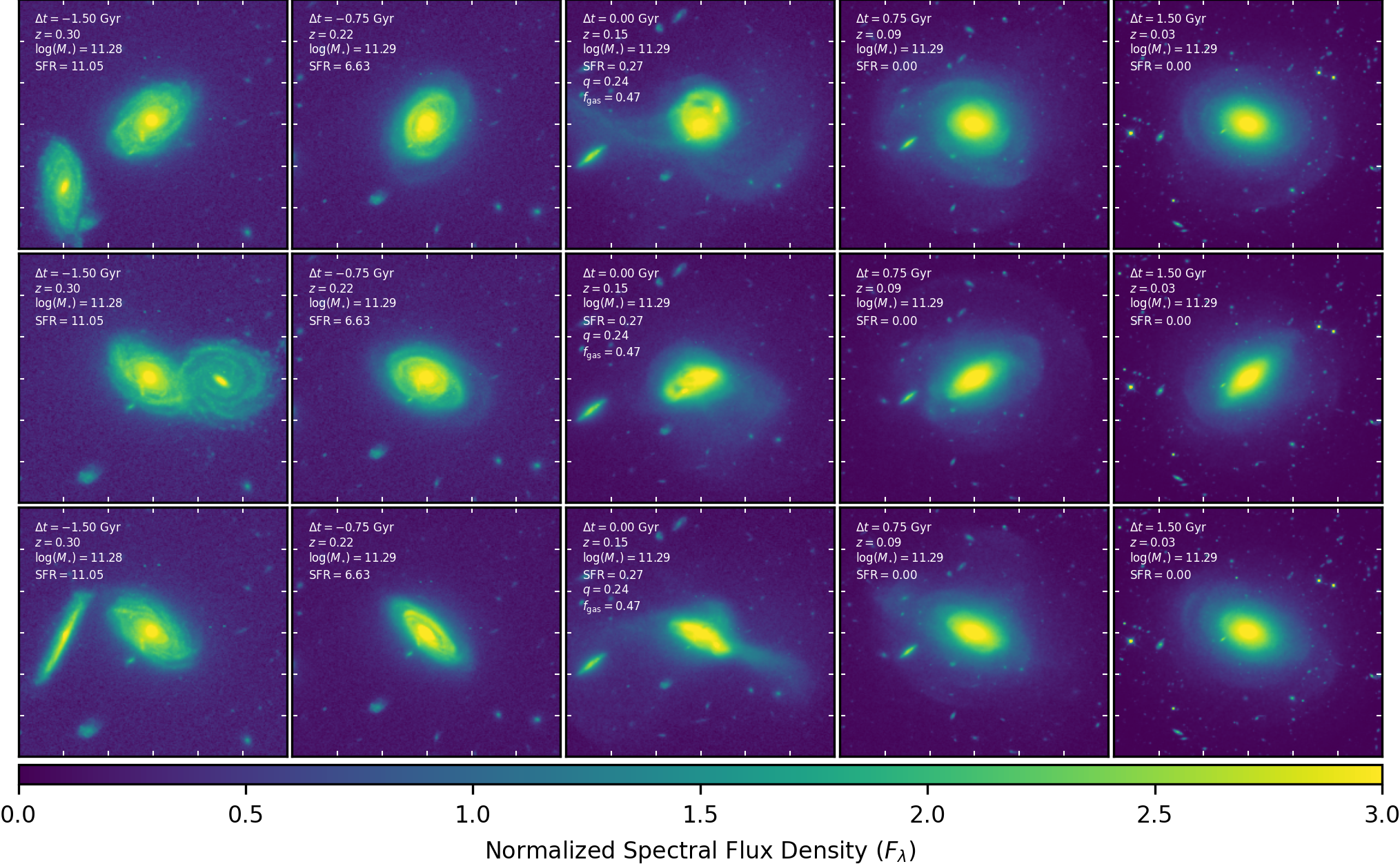}
\caption{Normalized three-channel mock images showing the merger histories of the minor merger. Similar to Figure~\ref{fig:CNNRGBRandomBG}, each row shows a different viewing angle, and the columns show five snapshots spanning from $1.5$ Gyr before the merger to $1.5$ Gyr after the merger. Each snapshot and viewing angle shares a randomly selected cutout from CANDELS, but unlike in Figure~\ref{fig:CNNRGBRandomBG}, here the same static background cutout is used throughout the time evolution of the merger. While each background remains centered on the same position, more objects become visible with redshift evolution due to our treatment of the FOV. This is just one example of the static background variants.}
\label{fig:CNNRGBStaticBG}
\end{figure*}

For each merger, we create mock images over 3 and 3.5 Gyr intervals centered on the time of coalescence for the minor and major mergers, respectively. We chose to extend the interval for the major merger by an additional 500 Myr pre-coalescence because it exhibits observable windows much earlier than the minor merger. Moreover, we sample the mergers at a temporal resolution of $\Delta t\approx50$ Myr for six different viewing angles. Figure~\ref{fig:CNNRGBRandomBG} shows a subset of images that span the interval for both mergers with five snapshots (columns) and three viewing angles (rows), all with random backgrounds from CANDELS. Figure~\ref{fig:CNNRGBStaticBG} is similar, but with a static background cutout; i.e., for a given viewing angle, the same background is used throughout the time evolution of the merger rather than selecting a new random background for each combination of snapshot and viewing angle.\footnote{The position of each static background is fixed, but the FOV changes with redshift as $1 / (1+z)$. More objects become visible as $z\rightarrow0$.} The color bar denotes the normalized spectral flux density of the sum of the three HST filters. As mentioned in Section \ref{sec:mocks_pipeline}, the flux values are normalized between 0 and 1 and are stretched using \texttt{Astropy} with \texttt{asinh\_a}=$10^{-3}$ to reveal fainter morphological features. Each of the images are roughly evenly spaced in time relative to the merger (middle) to obtain a qualitative idea of how the galaxy has evolved before and after coalescence. Snapshots are labeled with their time relative to merger $\Delta t$, redshift $z$, stellar mass $\textnormal{log}(M_{*})$, and SFR. In addition, the snapshot of the merger is labeled with the progenitor mass ratio $q$ and the gas fraction $f_{\textnormal{gas}}$. The mock images of the major merger highlight one challenge that the network faces: a low contrast between the target galaxy and the background caused by lower S/N at higher redshift ($z_{\textnormal{merge}}=0.62$). Moreover, the minor merger has a relatively higher mass of log$(M_{\star}) \sim 11$ at lower redshift ($z_{\textnormal{merge}}=0.15$), producing images with much higher S/N.

\subsection{Zoobot Finetunable Classifier: ConvNeXt-nano}

A convolutional neural network (CNN) is a type of neural network designed primarily for vision tasks. The network architecture we use in this work is called ConvNeXt-nano \citep{liu2022convnet2020s}; specifically, the version of this model from the \texttt{FinetunableZoobotClassifier} \citep{zoobot2024}. ConvNeXt is competitive with vision Transformers, retaining the simplicity and efficiency of standard CNNs while achieving $87.8\%$ ImageNet top-1 accuracy. Moreover, finetunable classifiers substantially increase performance when compared to training a model from scratch \citep{zoobot2024}.

Galaxy merger detection is inherently challenging because mergers exhibit a wide range of morphological signatures that evolve as the progenitors interact, making the distinction between merging and nonmerging systems subtle and, in some cases, ambiguous. The Zoobot finetunable classifier was originally trained on approximately 840,000 galaxy images from \textit{Galaxy Zoo}. Rather than training a new network from scratch, we use this finetunable model as a baseline for our binary classification task ($\texttt{num\_classes}=2$, for ``nonmerger" or ``merger"), with pretrained weights from \citet{Schechter_2026}. Predictions that have a probability $P_{\textnormal{merger}} \geq 0.5$ are classified as a ``merger.'' In that work, the classifier was trained on nonmerging and merging galaxies from the TNG50-1 full box, enabling us to circumvent the issue that the subboxes contain too few mergers to train a new classifier.

A significant caveat is that the pretrained weights were obtained from galaxies spanning a redshift $z\in[1, 1.5]$, while our mergers cover $z\in[0, 0.9]$. As a result, the redshift-dependent differences in morphology and color may limit the network's ability to generalize the features learned during training and, in turn, bias the inferred merger observability timescales. The CNN can identify minor mergers but struggles to identify late-stage merger features across the board \citep{Schechter_2026}, further highlighting the challenge of identifying subtle morphological changes that may require more classification labels to accurately characterize.


\subsection{Observability Timescales} \label{sec:T_obs_methods}

We process our mock images through a ConvNeXt-nano CNN trained on the TNG50-1 full box to infer observability timescales. For all prescriptions, we analyze the images classified as ``merger'' over the time interval to determine whether the galaxy is observable as a merger from a given subbox snapshot and viewing angle. Moreover, we use Grad-CAM to identify the morphological features that influence the network's predictions and to interpret how observability evolves throughout a merger. We additionally consider the maximum and minimum 3D separation of the progenitors as indicators of merger stage. To supplement the subbox data, we use the TNG web API to obtain the subhalo positions from the full box and compute the separation at each snapshot prior to coalescence.

We compute the observability timescales based on whether a given viewing angle is classified as ``merger'' by the network at each subbox snapshot. The observability timescale is defined as

\begin{align}
    T_{\textnormal{obs}} = \sum_{i}\Delta t_{i}\delta_{i},
    \label{eq:Tobs}
\end{align}

\noindent where $\Delta t_{i}$ is the interval between midpoints adjacent to subbox snapshot $i$ and $\delta_{i}$ is 0 if the system is classified as ``nonmerger" or 1 if the system is classified as ``merger." These intervals roughly correspond to our sampled temporal resolution $\Delta t \sim 50$ Myr for times that are not endpoints. At the endpoints of the total interval, only $\sim \Delta t /2$ is added to $T_{\textnormal{obs}}$ if the merger is observable. We explore three methods for computing the observability timescales: (1) compute the observability timescale for each viewing angle with random backgrounds and average their results, (2) compute the observability timescale based on the number of viewing angles $N_{\textnormal{view}}$ classified as ``merger'' and (3) compute the observability timescale for each static background using the method described in (2), then average their results. Because method (2) uses an $N_{\textnormal{view}}$ criterion that determines which windows are observable, it does not have an associated standard error like methods (1) and (3).

\subsection{Grad-CAM: How is the Network Choosing Between Nonmerger and Merger?} \label{sec:gradcam_methods}

Grad-CAM is an XAI technique that produces a coarse, localized heatmap on an image that represents the importance of each region toward predicting a specified class. Gradients from the final convolutional layer flow from blue to red, with blue corresponding to the least influential regions and red corresponding to the strongest class activations. Tools like Grad-CAM are critical for interpreting the results of a CNN, helping to illuminate the black-box nature of these models by showing us which features matter, thereby building trust and understanding in the model's decisions. In this work, we also use Grad-CAM to identify which features the network associates with mergers rather than using it to simply validate its predictions. Although every image is drawn from the same two merger sequences, only some are expected to exhibit observable features such as tidal tails or double nuclei, and as a result, nonmerger predictions are acceptable. Grad-CAM therefore serves as a means of interpreting merger feature observability by identifying structures that drive the network's predictions as the galaxies evolve throughout the merger sequence.

\section{Results} \label{sec:results}

The following subsections discuss the results of galaxy merger classification of our mock images using both fully randomized backgrounds and static backgrounds, as well as the Grad-CAM (see Section~\ref{sec:gradcam_methods}) analysis of the two mergers. 

\subsection{Zoobot ConvNeXt: Random \& Static Backgrounds}

\begin{figure*}
\includegraphics[width=1.0\textwidth]{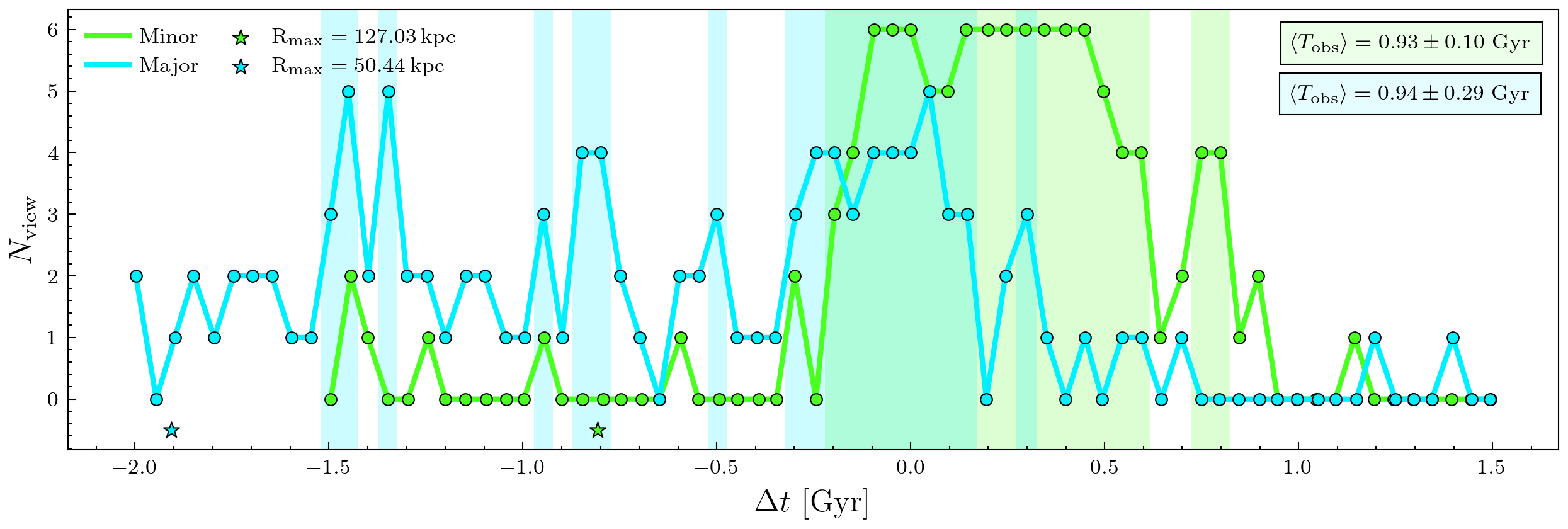}
\caption{Using our mock imaging with distinct randomly selected backgrounds for each image, we show the number of viewing angles classified as ``merger'' by the CNN as a function of time relative to coalescence. Shaded regions correspond to windows where the merger is observable from at least half of the viewing angles (see Table~\ref{tab:Tobs}). Both mergers have similar observability timescales but exhibit distinct observability patterns, including discontinuous observability windows and an uneven distribution of observability in the pre- and post-merger stages. This heightens the sensitivity of empirically derived merger timescales and rates to selection effects.}
\label{fig:CNNPerformanceRand}
\end{figure*}

\begin{deluxetable*}{llllllll}
\tablewidth{0pt}
\tablecaption{Observability Timescales of Different Methods}
\tablehead{
\colhead{Merger} &
\colhead{$T_{\textnormal{obs}}^{1}\;[\textnormal{Gyr}]$} & \colhead{$T_{\textnormal{obs}}^{2}\;[\textnormal{Gyr}]$} & \colhead{$T_{\textnormal{obs}}^{3}\;[\textnormal{Gyr}]$} & \colhead{$T_{\textnormal{obs}}^{4}\;[\textnormal{Gyr}]$} & \colhead{$T_{\textnormal{obs}}^{5}\;[\textnormal{Gyr}]$} & \colhead{$T_{\textnormal{obs}}^{6}\;[\textnormal{Gyr}]$} &
\colhead{$\langle T_{\textnormal{obs}} \rangle$}
}
\startdata
Minor & 1.49 & 1.14 & 0.94 & 0.89 & 0.64 & 0.50 & $0.93 \pm 0.10$ \\
Minor (static) & $1.32 \pm 0.07$ & $1.14 \pm 0.10$ & $0.94 \pm 0.09$ & $0.84 \pm 0.05$ & $0.67 \pm 0.05$ & $0.56 \pm 0.06$ & $0.91 \pm 0.13$ \\
Major & 2.52 & 1.57 & 0.89 & 0.49 & 0.15 & $\sim 0$ & $0.94 \pm 0.29$ \\
Major (static) & $2.16 \pm 0.31$ & $1.61 \pm 0.49$ & $0.89 \pm 0.66$ & $0.52 \pm 0.45$ & $0.13 \pm 0.11$ & $0.01 \pm 0.02$ & $0.89 \pm 0.61$ 
\enddata
\tablenotetext{}{\textbf{Note.} $T_{\textnormal{obs}}$ is the sum of each window $\Delta t$ where the $N_{\textnormal{view}}$ criterion is satisfied, denoted by the superscript. A natural fiducial choice is $N_{\textnormal{view}}=3$ which corresponds to the question: Does the network classify at least half of the viewing angles as ``merger?" The static background results are reported as the mean and standard deviation of each dataset. $\langle T_{\textnormal{obs}} \rangle$ is the viewing-angle-averaged observability timescale, which corresponds to 30 unique timescales for the static backgrounds (6 viewing angles x 5 static backgrounds).}
\end{deluxetable*}\label{tab:Tobs}

First, we investigate the minor and major mergers over a 3 and 3.5 Gyr interval, respectively, for the mock images that include distinct, randomized backgrounds for each combination of subbox snapshot and viewing angle. Figure~\ref{fig:CNNPerformanceRand} shows the number of merger classifications for each galaxy throughout the interval centered on the time of coalescence. Because a primary objective is to quantify the merger observability timescale, our initial assumption is that every image in our dataset is a merger, including long before and after coalescence. Therefore, image labels across the merger sequence serve as a baseline for evaluating the model's predictions about observability. Each snapshot has the potential for six merger classifications in total corresponding to each viewing angle, so snapshots with more ``merger'' classifications have clearer merger observability from multiple orientations. Naturally, many mock images are classified as ``nonmerger" in each system where morphological disturbances have yet to present themselves, have subsided, or are too subtle for the CNN to register. 

Both mergers exhibit discontinuous observability windows that are unevenly distributed between the pre- and post-merger stages. The minor merger is observable starting only $\sim 200$ Myr before coalescence and up to $\sim 800$ Myr after coalescence, in a nearly continuous observability window. In contrast, the major merger is observable mostly in the pre-merger stage, including up to $-1.5$ Gyr before coalescence, with gaps of up to several hundred Myr between observability windows. The longest continuous observability window for the major merger spans from $\sim -300$ Myr to $\sim 200$ Myr post-merger.

This stochastic and lopsided nature of merger observability windows throughout these multi-Gyr merger events illustrates  that empirical constraints on merger fractions and merger timescales may often be significant underestimates. 
Our results highlight that, owing to discontinuous observable merger phases and variation in pre- and post-merger observability, observed merger timescales and merger fractions are even more sensitive to the selection criteria used than if the observed merger phase were continuous and evenly distributed about the merger time. 

The per-galaxy merger rate can be expressed as the merger fraction divided by the observability timescale and should therefore be more robust, insofar as selection effects impact the observable merger fraction and observable merger timescale in the same manner. However, in practice these quantities are usually estimated via either the galaxy pair fraction or the fraction of galaxies with visible morphological disturbances. In general, these will have different dependencies on the merger mass, mass ratio, and redshift. 

These two case studies highlight the difficulty in defining exact merger stages in time; the major merger exhibits morphological disturbances long before coalescence, while the minor merger only starts to show morphological signatures of merging around the time of coalescence, with stronger and more enduring disturbances despite its relatively smaller mass ratio. The lower redshift and higher total mass of the minor merger likely also contribute to the visibility of morphological disturbances during and after coalescence. Moreover, the progenitors of the major merger spend more time interacting beforehand, leading to the galaxy's asymmetric morphology and high observability between its maximum 3D separation and the time of merger. 

\begin{figure*}
\includegraphics[width=1.0\textwidth]{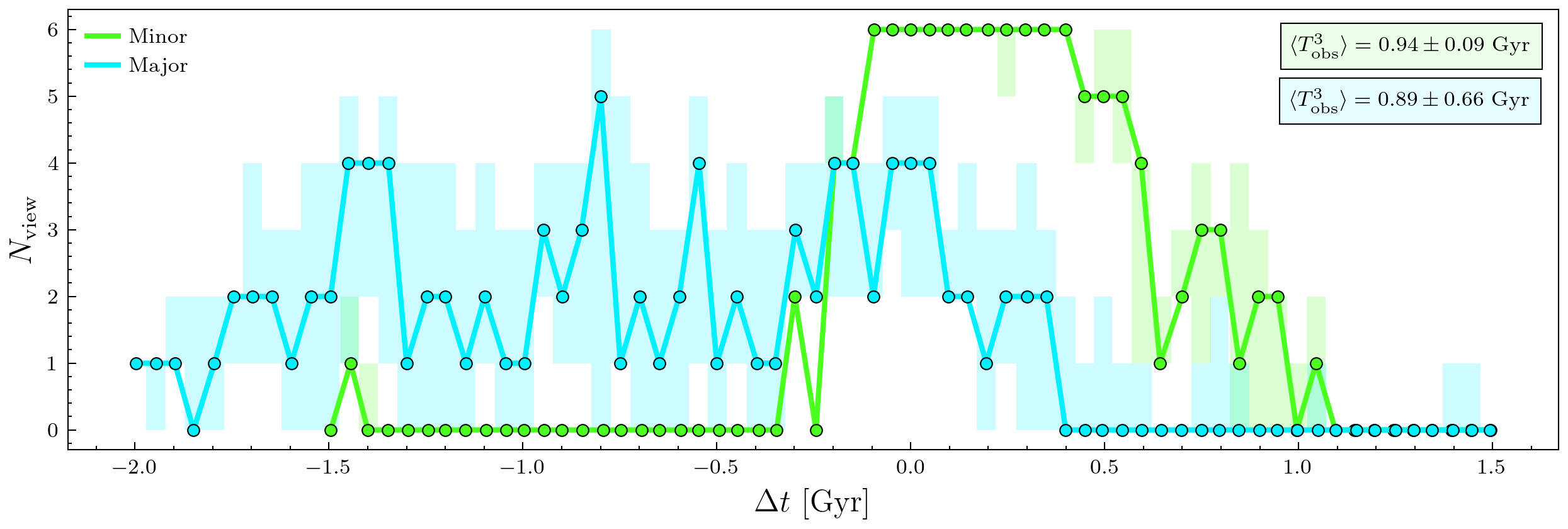}
\caption{Similar to Figure~\ref{fig:CNNPerformanceRand}, the number of viewing angles classified as ``merger'' are shown as a function of time relative to coalescence for both the major and the minor mergers. Here, the mock images for a given merger use the same static background throughout its evolution, rather than a distinct randomly selected background for each snapshot as in Figure~\ref{fig:CNNPerformanceRand}. This exercise is repeated for five different static backgrounds for each viewing angle, for each merger, and the number of ``merger" viewing angles shown is the median of the results for the five static backgrounds. Shaded regions highlight the corresponding minimum and maximum number of ``merger" viewing angles at each subbox snapshot. The insets in the top right  report the the mean and standard deviation of the total observability timescales for these five backgrounds, defined as the total time during which at least three viewing angles are classified as ``merger".  Observable windows are still discontinuous and unevenly distributed across the pre- and post-merger stages.
}
\label{fig:CnnStaticMedian}
\end{figure*}

We also explore the variation in CANDELS backgrounds and their influence on the network's predictions by creating five other datasets with our SKIRT images. Each dataset consists of images with one (randomly chosen) static background shared between all snapshots and orientations to minimize variability in the background environment, although the FOV scales with redshift as $1 / (1+z)$. Figure~\ref{fig:CNNRGBStaticBG} shows one example of a static background for the minor merger, for three different viewing angles. Figure~\ref{fig:CnnStaticMedian} shows observability evolution of each merger, this time shown as the median number of ``merger" viewing angles for these five static backgrounds. Shaded regions highlight the area between the minimum and maximum number of viewing angles with ``merger" classifications. The median observability trends for these static backgrounds qualitatively mirror the results for the fully random backgrounds. Thus, while the noise level and presence of foreground/background sources in a given image may significantly influence the CNN predictions for a single image, we conclude that the model predictions as a whole are robust across a variety of environments.

Table~\ref{tab:Tobs} shows the observability timescales as a function of $N_{\textnormal{view}}$ for both random and static background variants. In each case, the superscript denotes the number of $N_{\textnormal{view}}$ ``merger" classifications needed to be considered observable. Requiring that at least half of the viewing angles for a given subbox snapshot are classified as ``merger,'' we infer an observability timescale of $T_{\textnormal{obs, minor}}^{3}=0.94$ Gyr and $T_{\textnormal{obs, major}}^{3}=0.89$ Gyr—a reasonable result for mergers with a high gas fraction \citep{Lotz_mass_ratio_2010,Lotz_gas_frac_2010}.

The static background experiment reveals an average observability timescale $\langle T_{\textnormal{obs, minor}}^{\textnormal{static}}\rangle=0.94 \pm 0.09$ and $\langle T_{\textnormal{obs, major}}^{\textnormal{static}}\rangle=0.89 \pm 0.66$ Gyr for $N_{\textnormal{view}}=3$, which is in good agreement with the corresponding randomized backgrounds. Notably, the observability timescale of the major merger has a much larger spread, which could be related to a combination of its relatively lower stellar mass and higher redshift; the network is less able to distinguish faint merger features in this case, and it may also be more likely to conflate foreground or background sources with the merging system.

As the $N_{\textnormal{view}}$ criterion increases, the observability timescale decreases, as stricter ``merger'' classification thresholds will result in less observable windows. The minor merger features a range $T_{\textnormal{obs}}=1.49$ Gyr to $T_{\textnormal{obs}}=500$ Myr for $N_{\textnormal{view}}=1$ and $N_{\textnormal{view}}=6$, respectively. Because the minor merger exhibits nearly continuous observability around coalescence, it retains a relatively large observability timescale when all viewing angles are classified as ``merger.'' In contrast, the major merger exhibits a wider range of $T_{\textnormal{obs}}=2.52$ Gyr to $T_{\textnormal{obs}}=0.15$ Gyr for $N_{\textnormal{view}}=1$ and $N_{\textnormal{view}}=5$, respectively. Greater variability in its observability across viewing angles produces a wider range of timescales. At $N_{\textnormal{view}}=6$, the major merger has $T_{\textnormal{obs}}\sim0$ Gyr because no snapshots have all six viewing angles classified as ``merger.'' The results of the static backgrounds reveal similar behavior, with the uncertainty in the major merger's observability timescale decreasing as $N_{\textnormal{view}}$ increases.


\subsection{Grad-CAM: Merger vs. Nonmerger Heatmaps}

\begin{figure*}
\gridline{\fig{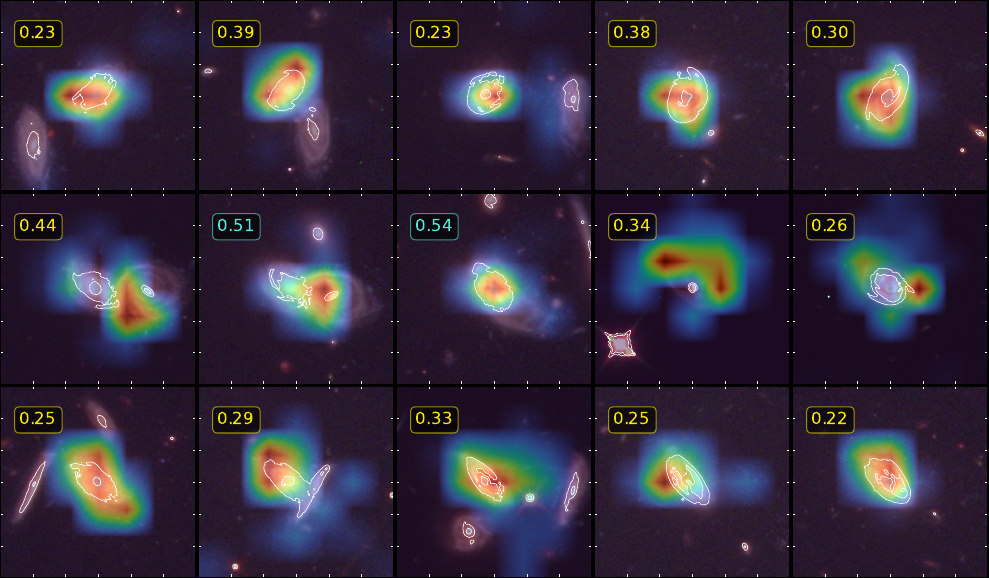}{1.0\textwidth}{}}
\vspace{-20pt} 
\gridline{\fig{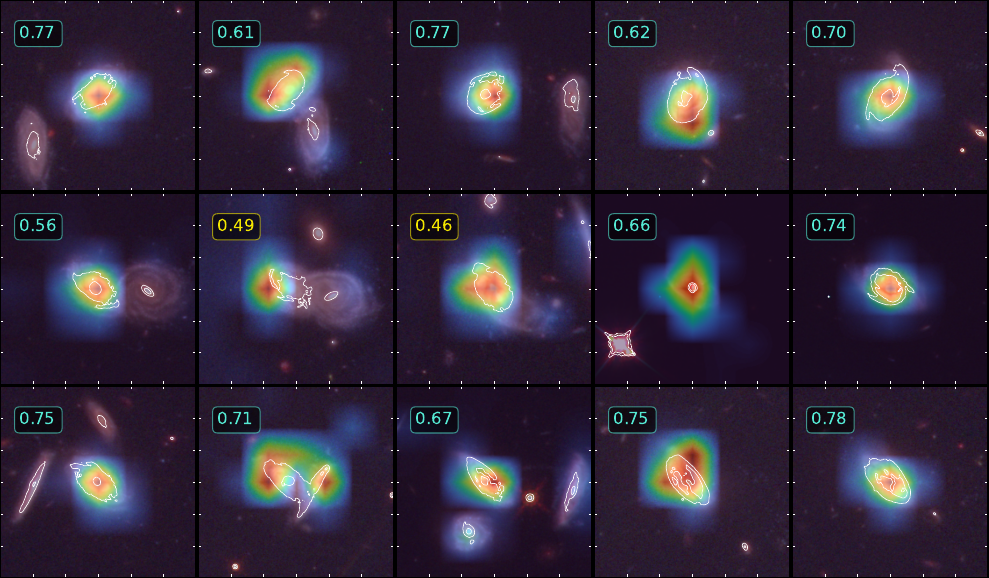}{1.0\textwidth}{}}
\vspace{-15pt} 
\caption{A comparison of the minor merger's ``merger'' and ``nonmerger'' class activations for the same three viewing angles and redshifts as the previous figures. The upper panel shows Grad-CAM merger class activations where blue probabilities are displayed for ``merger'' classifications and yellow probabilities for ``nonmerger'' classifications. In contrast, the lower panel highlights nonmerger class activations with the color-scheme inverted. White contours highlight the 3 and 5 sigma brightest regions in both panels. Heatmaps corresponding to merger are generally more dispersed across the image, emphasizing extended tidal tails and in some cases, multiple nuclei.}
\label{fig:GradCAM}
\end{figure*}

Figure~\ref{fig:GradCAM} shows Grad-CAM ``merger'' and ``nonmerger'' class activation images for the minor merger with fully random backgrounds at a time resolution $\Delta t=300$ Myr. The left and right panels show heatmaps that correspond to merger or nonmerger classifications, respectively. Each Grad-CAM image is labeled with its corresponding probability of being classified as ``merger'' (left) or ``nonmerger'' (right) and colored appropriately for a positive prediction corresponding to the activated class, blue for positive and yellow for negative. Recall that any probability $P_{\textnormal{merger}} \geq 0.5$ is classified as a ``merger.'' Notice the general difference between heatmaps that correspond to a merger versus a nonmerger prediction: Grad-CAM reveals that the network focuses strongly on extended morphological features such as tidal tails and multiple nuclei when predicting a merger. Meanwhile, nonmerger class activations are more concentrated on the galaxy's center, and the heatmap is not as dispersed throughout the image, often highlighting only one region that reflects the target galaxy's general shape. These heatmaps reflect the results of \citet{Schechter_2026}, including the network's insensitivity to background sources.

\subsection{sSFR Enhancements: Starbursts \& Quenching} \label{sec:sSFRenh}

Finally, we examine the evolution of star formation throughout the mergers, including whether the mergers are associated with enhancements in the specific star formation rate (sSFR). Note that we compute the enhancements at the temporal resolution of the full box snapshots using the group catalogs, since the SFR is not easily obtained in the subbox snapshots (see Section \ref{sec:ssl}). \citet{Patton2020} studied how the sSFR of massive galaxies ($M_{\star}>10^{10}\:M_{\odot}$) depends on the distance to their closest companions and found that enhancements in IllustrisTNG galaxies are seen throughout $0\leq z < 1$ for galaxies with close companions, extending out to 280 kpc in 3D separation. In particular, they found that the mean sSFR is enhanced by a factor of $2.0\pm0.1$ in the TNG100-1 simulation at small separations ($\sim 15$ kpc). 

\begin{figure*}
\includegraphics[width=1.0\textwidth]{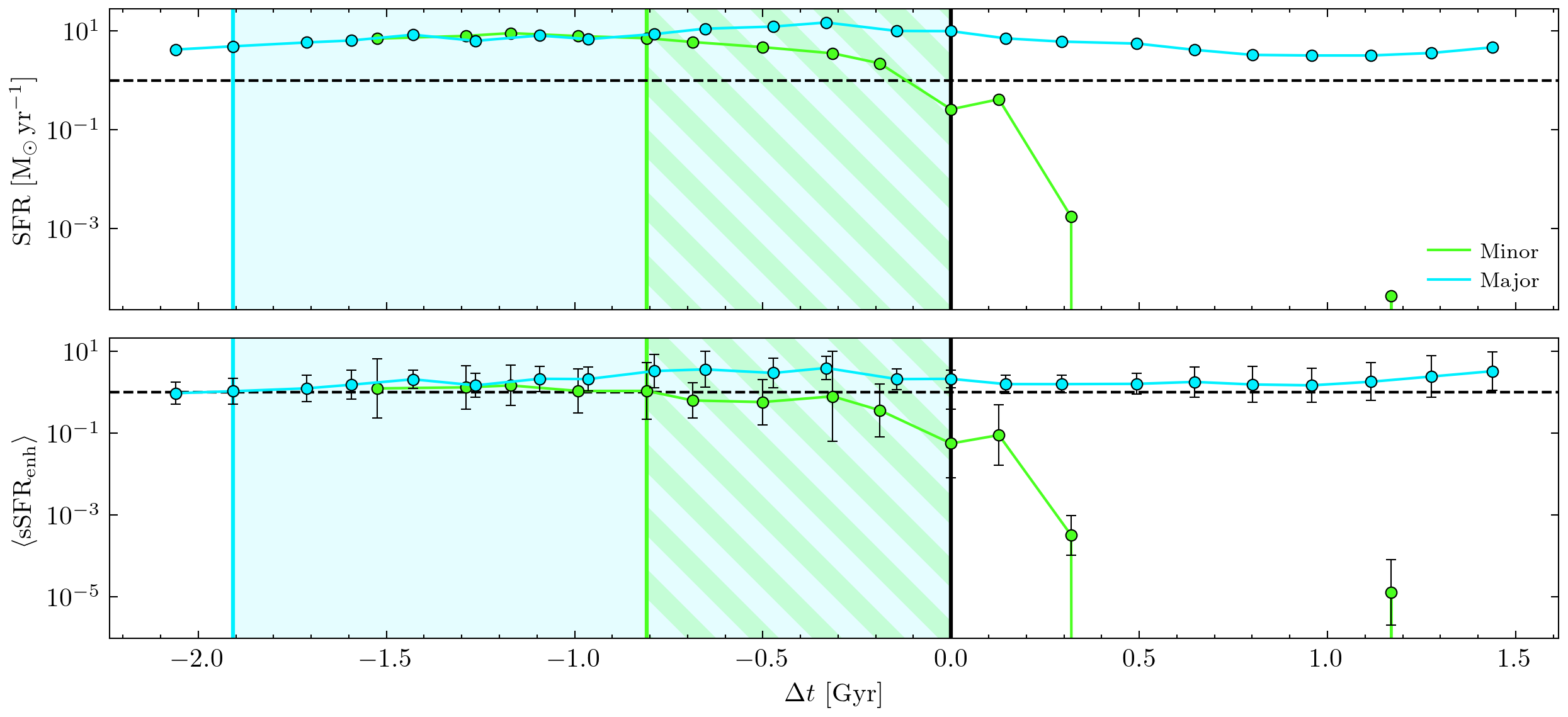}
\caption{The evolution of star formation rate and specific star formation rate enhancement as a function of time relative to the merger. Using the group catalog data for the full-box snapshots spanning each merger, we compute the geometric mean of sSFR enhancements by comparing 10 nonmerger controls at every full box snapshot, each of which is mass matched to the total merging galaxy mass at the time of the merger. The maximum and minimum 3D separation are denoted for each merger by the sold black lines and the shaded/hatched regions. The minor merger undergoes strong quenching following coalescence, while the major merger yields a mild sSFR enhancement (up to a factor $\sim 4$) for close to a Gyr prior to coalescence. The SFRs reported on the merger images in Figures~\ref{fig:RGBMerger}, \ref{fig:CNNRGBRandomBG}, and \ref{fig:CNNRGBStaticBG} are slightly different because they were obtained by summing the SFRs of gas cells in the region defined by our FOV, rather than the subhalo SFR from the full-box group catalog. Additionally, the scale factor is slightly offset between its full box and subbox counterpart, which also contributes to this small difference.}
\label{fig:sSFR}
\end{figure*}

For each merger, we selected 10 nonmerger control galaxies matched to its stellar mass at coalescence, initially requiring a match within 0.1 dex and incrementing the tolerance by 0.1 dex if insufficient controls were found. All controls were matched within 0.1 dex with the exception of the minor merger, for which the tolerance was increased from 0.1 to 0.6 dex before obtaining a complete set of unique controls. We additionally require $\textnormal{SFR}_{\textnormal{control}}>0$ for a meaningful comparison. Figure~\ref{fig:sSFR} reveals that the minor merger is rapidly quenched shortly after coalescence, whereas the major merger exhibits moderate sSFR enhancements throughout the merger sequence.

Galaxy interactions can trigger AGN in addition to star formation, with enhanced AGN fractions observed at small pair separations \citep{Ellison_2011}. TNG's AGN feedback modes may help explain the contrasting SF enhancements in our major and minor mergers. The remnant SMBH mass from the minor merger is $4.38\times10^8 M_{\odot}$ and it exhibits negligible growth ($<0.2\%$) during the merger. This is well above the $10^8\,M_{\odot}$ threshold for kinetic AGN feedback in the TNG sub-grid models. Thermal feedback is generally less efficient at removing cold gas and quenching star formation in merging galaxy nuclei, because much of the energy is rapidly radiated away. In contrast, kinetic feedback suppresses cooling through momentum bursts that shock the surrounding gas. Kinetic feedback begins to dominate in massive galaxies ($M_{\star}>10^{10.5}$) at $z=0$, where it is associated with suppressed star formation and quenching \citep{Weinberger2016, Weinberger_2018}; this behavior is consistent with our minor merger. In contrast, the major merger is lower mass and takes place at higher redshift; thermal feedback is more prevalent in this regime, potentially allowing the galaxy's sSFR enhancements to persist. At the time of coalescence $\Delta t=0$, the major merger exhibits a factor $\sim 4$ enhancements, while the minor merger shows no enhancements. The two systems' contrasting SFR histories underscore the sensitivity of pre- and post-merger selection methods to the complex interplay of merger dynamics, star formation, and AGN feedback.

\section{Discussion} \label{sec:discussion}

Constraining merger timescales, and consequently the galaxy-galaxy merger rate, is challenging because it requires a statistically representative sample of diverse galaxies spanning a range of morphologies and physical properties. The TNG50 subboxes prioritize temporal resolution, sacrificing statistical completeness for detailed case studies and preventing us from obtaining a cosmologically averaged observability timescale. Nevertheless, our measurements provide an opportunity to examine at high time resolution how merger observability relates to the physical properties of the system and to discuss caveats of our CNN-based observability timescale estimates. 

\citet{Lotz_gas_frac_2010} found a strong correlation between gas fraction and morphological asymmetries of all mass ratios, with observability timescales lasting up to 300 Myr for $f_{\textnormal{gas}}\sim20\%$ and up to 1 Gyr for $f_{\textnormal{gas}}\sim50\%$. In our case studies, we analyze two relatively gas-rich ($f_{\textnormal{gas}}=0.51$ and $f_{\textnormal{gas}}=0.68$) mergers and measure observability timescales ranging from 830 Myr to 1.03 Gyr for the minor merger and 650 Myr to 1.23 Gyr for the major merger based on the viewing-angle-averaged observability. Although the lower $N_{\textnormal{view}}$ thresholds are relatively permissive, our $N_{\textnormal{view}}=3$ criterion yields a timescale that is broadly consistent with previous estimates for high gas-fraction mergers. This agreement is encouraging, demonstrating that CNN-based classifications can recover physically reasonable observability timescales, while emphasizing the importance of the classification criterion used to define observability.

The progenitor mass ratio is another important property of mergers. In addition to the strength and duration of morphological disturbances, different mass ratios tend to bias merger observability depending on the classification method \citep{Lotz_mass_ratio_2010,Casteels_2014,Bottrell_2024}. Minor mergers are generally expected to be more frequent than major mergers, although their relative rates depend on stellar mass and redshift, with minor mergers exhibiting relatively little evolution in their merger rate \citep{LotzMajorMinorMergers2011,Lopez-Sanjuan_2012,rodriguez-gomez_merger_2015,Conselice2022}. Exploring how CNNs interpret observability for a wider range of mass ratios and a larger sample size would therefore be a natural avenue to expand on this work. In particular, investigating whether there is a notable difference in the network's observability predictions for minor mergers, especially when comparing gas-poor and gas-rich systems, will help further constrain observability timescales. 

Finally, it is worth considering the CNN itself and its role in morphological classification, which we use to infer merger observability timescales. \citet{Schechter_2026} trained their network on mergers from TNG50 at $z\in[1, 1.5]$ while our two mergers lie on $z\in[0, 0.9]$. Despite this difference in redshift, we recover physically reasonable timescales, although the impact of redshift-dependent changes in morphology and color on the network's predictions merits additional study in future work. This would be particularly important for training future models at even higher redshift, such as for mock JWST observations.

A key result of \citet{Schechter_2026} is that the network struggles to identify late-stage merger features; in contrast, the work of \citet{MUMMIS2024} handles these systems by incorporating post-merger classifications into its deep learning framework \citep{MummisII2026}. Expanding our classification framework to explicitly look for morphological indicators of merging in post-merger systems could lead to additional observable windows and larger inferred observability timescales. This broader classification scheme would allow morphological signatures to be characterized across several stages of the merger. Additionally, the CNN was trained using a 500 Myr window centered on the time of coalescence, which may bias predictions toward features associated with the immediate pre- and post-merger stages. 

The CNN may also associate specific star-formation-rate enhancements with galaxy mergers. For example, our major merger exhibits sustained sSFR enhancements throughout the merger sequence, which may contribute to the variable observability windows leading up to coalescence in addition to the galaxy's highly disturbed morphology. This is consistent with the interpretation of \citet{Schechter_2026}, who found that many nonmergers classified as ``merger" tended to have a higher sSFR; the bluer color and clumpy morphology of star-forming regions may contribute to ``merger" classifications. 
Further experiments spanning a broader range of sSFR and merger properties will be useful to probe the relative influences of sSFR enhancements and galaxy morphology on merger observability.

\section{Conclusions} \label{sec:highlight}


In this work, we perform a novel analysis of galaxy merger observability timescales at high temporal and spatial resolution, using the subbox data from the TNG50 simulation. We identified two gas-rich galaxy mergers that are well-contained within a TNG50 subbox throughout the merger. One (the ``major" merger) is a nearly-equal-mass merger ($q=0.92$) at $z=0.62$ between disk galaxies with a combined stellar mass of $\sim 3\times10^{10}M_{\odot}$. In contrast the ``minor" merger is more massive ($M_* \sim 2\times10^{11} M_{\odot}$), occurs at lower redshift ($z=0.15$), and just barely meets its ``minor" designation with a mass ratio of $q=0.24$. 

We created mock HST images of these subbox mergers with the SKIRT radiative transfer code at $50$ Myr intervals over a 3-3.5 Gyr time span, for 6 viewing angles of each snapshot, leveraging the high temporal resolution of the subboxes to conduct detailed case studies of merger observability timescales. The mock images were analyzed using a binary (``nonmerger'' or ``merger'') classification scheme under the \texttt{FinetuneableZoobotClassifier} framework, with pretrained weights that were created by training on the TNG50 full box \citep{Schechter_2026}. Our main results can be summarized as follows.

\begin{itemize}
    \item The average merger observability timescale is $\sim 0.9$ Gyr for both the major and the minor merger, when the timescale is defined either as the average over all viewing angles or as the time for which the system is classified as a merger from at least half of the viewing angles.
    \item Both mergers have discontinuous observability windows that are unevenly distributed between the pre- and post-merger stages. The minor merger has a nearly continuous observability window that begins only $\sim 200$ Myr before merger; it is observable up to $\sim 800$ Myr after coalescence. The major merger is mostly observable in the pre-merger phase, up to $\sim 1.5$ Gyr before merger, with multiple gaps of up to several hundred Myr. 
    \item For the minor merger, at least one viewing angle has a ``merger" classification for $1.32 \pm 0.07$ Gyr (averaged over five static backgrounds), while all six viewing angles are classified as merger for $0.56 \pm 0.06$ Gyr. The major merger timescales vary more with the number of viewing angles classified as ``merger" -- from $2.16\pm0.31$ Gyr for at least one viewing angle to virtually zero for all six viewing angles.
    \item Despite the similarity of their overall merger observability timescales, the differences in mass ratio, total mass, and redshift between these two mergers all contribute to the different trends in observability fraction and timescale with merger stage and viewing angle. This indicates that empirical estimates of galaxy pair fractions, morphological merger fractions, merger timescales, and merger rates are all more sensitive to selection effects than if a continuous observability window centered on the merger time were assumed. 
    \item The major merger shows modest enhancements in sSFR throughout the merger (up to a factor $\sim 4$), relative to a mass-matched sample of non-merging galaxies. In contrast, the minor merger is rapidly quenched post-merger. The latter is consistent with expectations for a low-redshift, massive galaxy containing a black hole above the $10^8 M_{\odot}$ mass threshold for triggering kinetic AGN feedback in the TNG simulations.
    \item Analysis of our mock images with the XAI Grad-CAM technique reveals that the in images classified as ``merger," the CNN typically focuses on the circumgalactic region, while the nuclear galactic region is typically deemed more important in ``non-merger" classifications. This provides additional evidence that the CNN is correctly using morphological merger signatures such as tidal tails or multiple nuclei to differentiate between mergers and non-mergers.
\end{itemize}


Our findings regarding the short-timescale variability of observable galaxy merger signatures demonstrate the complexity inherent in estimating merger timescales, fractions, and rates using observational data. Focusing on just two simulated galaxy mergers from TNG50 as case studies, we find significant differences in their pre- and post-merger observability, in the discontinuity of their observability windows, and in the trends with viewing angles, {\em despite} their having very similar merger observability timescales overall. These differences arise from the interplay of merger dynamics, star formation, and AGN feedback in each case, as well as the impact of redshift, mass, and mass ratio on the observability of merger features. Such effects are unlikely to be well captured by simple prescriptions for the evolution of the galaxy merger rate with redshift, mass and mass ratio. Future work with a larger and more diverse sample of galaxy mergers will be crucial for calibrating accurate merger timescales for use in both gravitational-wave and galaxy evolution studies.


\begin{acknowledgments}

LB and AF acknowledge support from NSF award AST-2307171. The computations in this paper were run on HiPerGator, the University of Florida's high-performance computing resource.


\end{acknowledgments}

\begin{contribution}

Austin Fraley led the dataset creation, analysis, and presentation of results in this paper, with assistance and guidance from Laura Blecha. Aimee Schechter developed the original mock image pipeline and binary CNN classifier for TNG50 merging and nonmerging galaxies. Aimee Schechter and Julia Comerford contributed to the analysis and interpretation of results, as well as edits to the manuscript. Xuejian Shen contributed expertise and resources to the creation of the simulated images using the SKIRT radiative transfer code. 


\end{contribution}

\bibliography{sample701, references_aimee}{}
\bibliographystyle{aasjournalv7}



\end{document}